# Comment on “Endurance beyond 10 billion cycles in wurtzite ferroelectrics by confining nitrogen vacancies”

James L. Hart
*U.S. Naval Research Laboratory, Washington DC, USA*
james.l.hart88.civ@us.navy.mil

In Ref. (*1*), R. Wang *et al.* demonstrate improved ferroelectric endurance in superlattices of AlN and Sc-alloyed AlN (ScAlN or AlScN). This improved performance is attributed to the suppression of nitrogen vacancy ($V_N$) clustering. Here, we critically review the electron microscopy experiments presented in Ref. (*1*) and argue that these measurements do not support the claims regarding $V_N$.

The primary evidence for $V_N$ in Ref. (*1*) is based on scanning transmission electron microscopy (STEM) electron energy loss spectroscopy (EELS). The authors claim to measure the ratio of the N *K*-edge intensity to the Sc *L*-edge intensity, which is used as a proxy for the local N composition. The authors claim that this method allows a “semi-quantitative” measure of the $V_N$ distribution. There are two issues with this analysis. First, the N *K*-edge and Sc $L_{3,2}$-edges almost completely overlap, and the spectral features analyzed in Ref. (*1*) contain contributions from both N and Sc. Hence, without validation, the peak-ratio method implemented in Ref. (*1*) is not a reliable measure of the relative N/Sc composition. Second, attributing spatial changes in the measured N/Sc ratio specifically to $V_N$ requires the local Sc composition to be spatially uniform. In contrast, there are several recent reports showing Sc clustering in ScAlN.

An example EELS spectrum from Ref. (*1*) is shown in Figure 1. We have labeled the peak at 403.1 eV as ‘peak A’ and the peak at 407.5 eV as ‘peak B’. In Ref. (*1*), peak A is identified as the N *K*-edge, and peak B is identified as the Sc *L*-edge. Ref. (*1*) uses the ratio of these two peaks (the A/B intensity ratio) to track $V_N$. This peak assignment is inconsistent with the literature: prior studies of ScAlN have labeled these peaks as the Sc $L_3$ and $L_2$ edges, while also noting that they overlap with the N *K*-edge (*2-4*).

For reference, we plot the Sc $L_{3,2}$-edges from two materials that do not contain N: elemental Sc and $Sc_2O_3$. For elemental Sc, there are peaks at 402 eV and 406 eV. These are the well-known $L_3$ and $L_2$ edges of Sc. For $Sc_2O_3$, the $L_3$ and $L_2$ edges are pushed to slightly higher energy (as expected), and both edges are split owing to crystal field effects. Because the Sc $L_{3,2}$ transitions ($2p \rightarrow 3d$) probe highly localized $3d$ states, they manifest as sharp, intense resonance peaks (“white lines”). We also plot the N *K*-edge for AlN. In the absence of Sc, the first peak of the N *K*-edge is observed around 401 eV.

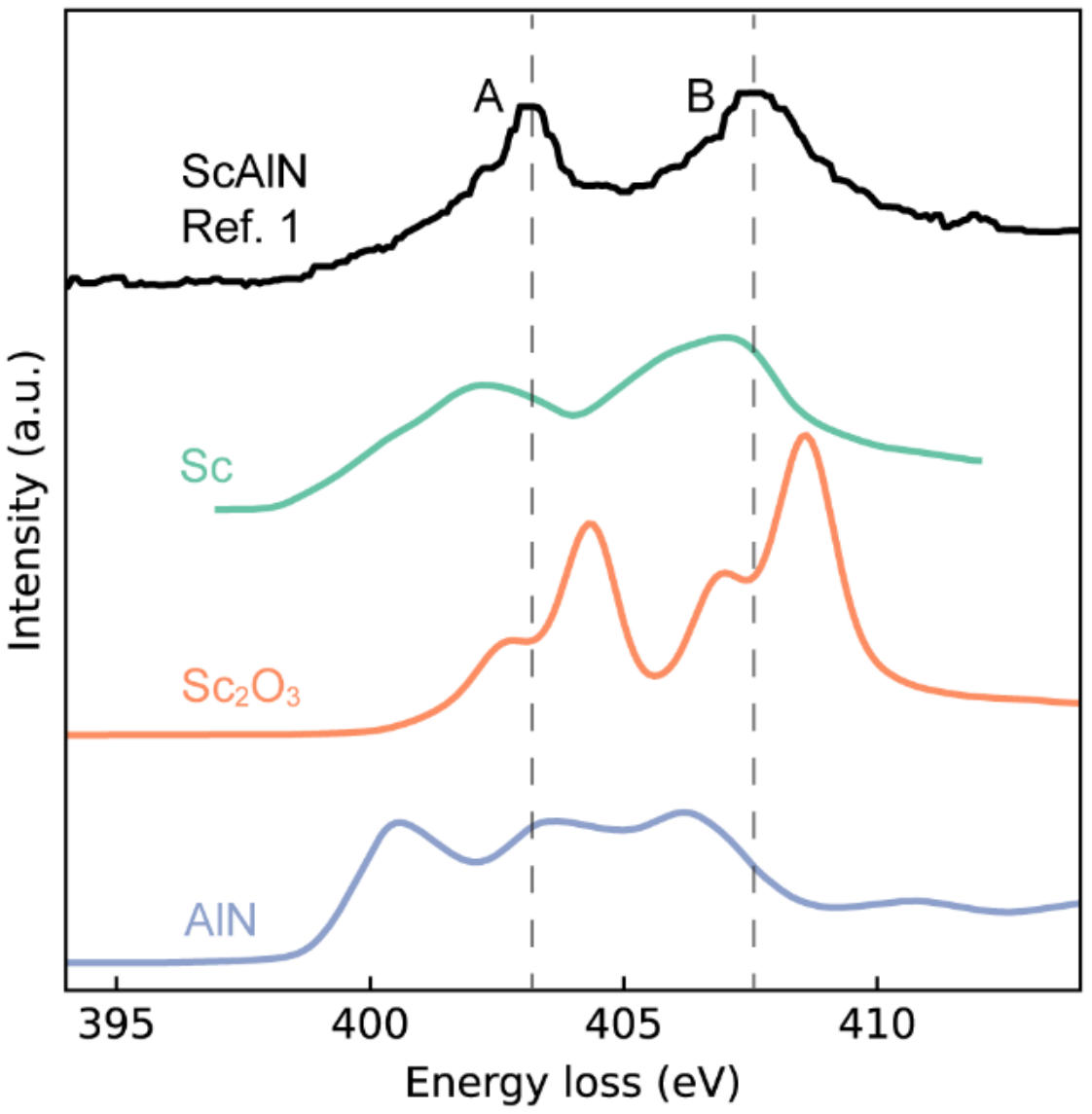

**Figure 1.** Comparison of the ScAlN EELS data reported in Ref. (*1*) with reference spectra of elemental Sc, $Sc_2O_3$, and AlN. Dashed lines are guides to the eye, highlighting peaks A and B. The ScAlN spectrum was obtained from the Zenodo dataset associated with Ref. (*1*); the elemental Sc spectrum is synchrotron X-ray absorption spectroscopy data digitized (with WebPlotDigitizer v4.8) from Ref. (*5*); the $Sc_2O_3$ spectrum is EELS data from the Gatan EELS Atlas; the AlN spectrum is EELS data digitized from Ref. (*6*). Spectra are vertically offset for clarity and normalized to the integrated intensity from 397 – 412 eV. All spectra are plotted on their published energy scales; no additional energy-axis shifts were applied.

Based on these reference spectra, peaks A and B clearly contain contributions from both the N $K$-edge and the Sc $L_{3,2}$-edges. As such, the measured A/B intensity ratio is not the N $K$-edge to Sc $L$-edge ratio, as stated in Ref. (*1*).

In some cases, overlapping EELS edges can be separated using model-based fitting, reference spectra, or simulations. However, such an approach would require validated reference or simulated spectra that account for the Sc concentration-dependent N $K$- and Sc $L_{3,2}$-edge fine structures in $Sc_{0.2}Al_{0.8}N$. Ref. (*1*) does not present such a validation. Moreover, if $V_N$ alters the local electronic structure, the associated changes in both the N $K$- and Sc $L_{3,2}$-edge fine structures would need to be incorporated explicitly into the analysis.

The second issue with this methodology is that it assumes a uniform Sc distribution. In contrast, several works have shown that ScAlN tends to form Sc-rich clusters (*7-9*). A local change in the Sc concentration from the nominal $Sc_{0.2}Al_{0.8}N$ to $Sc_{0.22}Al_{0.78}N$ would lead to about a 9% decrease in the local N/Sc ratio, even with full nitrogen occupancy. For comparison, in Ref. (*1*) the reported changes in the A/B intensity ratio are on the order of ~10%. Hence, even if the A/B intensity ratio did reflect the N/Sc ratio, the data presented in Ref. (*1*) could be explained with relatively small Sc concentration fluctuations, which have previously been observed in ScAlN.

Some of the authors of Ref. (*1*) published a related manuscript which similarly links the A/B intensity ratio with $V_N$ (*10*). This work presents a growth series of sputtered ScAlN, where the $Ar/N_2$ gas flow ratios were systematically varied. The authors report a correlation between the A/B intensity ratio and the $Ar/N_2$ gas flow ratio. However, this does not demonstrate a causal relationship between $V_N$ and the A/B intensity ratio. Changing the N flow rate can alter numerous material parameters (strain, grain size, secondary phases, and impurities), all of which could influence the Sc $L_{3,2}$- and N $K$-edge fine structures, which in turn would affect the measured A/B intensity ratio. Ref. (*10*) also reports an increase in the N fraction derived from energy-dispersive X-ray spectroscopy (EDS) with increasing $N_2$ flow (Table C1), but does not show how it separated the N $K\alpha$ and Sc $L\alpha$ contributions (392 vs. 395 eV), which are not resolved by conventional EDS.

In addition to the STEM-EELS analysis, Ref. (*1*) claims to observe $V_N$ using electron ptychography. The visualization of point defects in a three-dimensional crystal using electron ptychography is a major claim and represents the state-of-the-art in the field. As a recent example, Z. Dong *et al*. mapped O vacancies in a nickelate superconductor using electron ptychography (*11*). In their images, the material appears highly crystalline, and the metal sublattice has a relatively uniform intensity. In contrast, the O sublattice shows localized regions of diminished intensity. These regions are interpreted as O vacancies, and this interpretation is supported by quantitative electron scattering simulations. Other ptychography-based claims of vacancy visualization follow a similar framework (*12, 13*).

In Ref. (*1*), the main text states “the predominant point-defect contrast in bulk AlScN corresponded to missing nitrogen-column signals, which we assigned to nitrogen vacancies ($V_N$)”. The phrase “missing nitrogen-column signals” suggests a crystalline material with an N sublattice that is locally diminished, consistent with the studies mentioned above. However, the electron ptychography phase image presented in Ref. (*1*) does not match this description (Supplementary Figure 4). The right-hand side of the image shows the wurtzite crystal structure, but the left-hand side of the image appears highly defective. Both the nitrogen and metal sublattices are significantly disrupted. Hence, while there are “missing nitrogen-columns”, the cation-column contrast is also disrupted, and there is a general loss of crystalline order. In the absence of image simulations or a quantitative analysis showing that the contrast is specific to $V_N$, the image does not uniquely establish the presence of nitrogen vacancies.

In summary, the reported endurance improvements in Ref. (*1*) are not in dispute. EELS measurements show spatial variation in the overlapping N $K$-edge and Sc $L_{3,2}$-edge spectral range, and the ptychography shows locally disrupted contrast. Neither measurement, as analyzed, uniquely identifies nitrogen vacancies or tracks their redistribution during fatigue and recovery. Nitrogen-vacancy confinement remains a plausible interpretation, but it is not directly established by the microscopy.